\documentclass[twocolumn,
superscriptaddress,
 amsmath,amssymb,
 aps,
prb,
]{revtex4-2}

\usepackage{graphicx}% Include figure files
\usepackage{dcolumn}% Align table columns on decimal point
\usepackage{bm}% bold math
\usepackage{pgffor}
\usepackage{comment}
\usepackage{float}
\usepackage{color}
\usepackage[normalem]{ulem}
\usepackage{dsfont}
\usepackage{orcidlink}
\usepackage{mathtools}
\usepackage[dvipsnames]{xcolor}

\let\origdotlessi\i
\DeclareRobustCommand{\i}{\ifmmode{\mathrm{i}}\else\origdotlessi\fi}

\newcommand{\kvec}{\mathbf{k}}
\newcommand{\qvec}{\mathbf{q}}
\newcommand{\iwn}{\mathrm{i}\omega_n}
\newcommand{\inm}{\mathrm{i}\nu_m}
\newcommand{\garg}{\left(\kvec,\iwn\right)}
\newcommand{\gargbos}{\left(\qvec,\mathrm{i}\Omega_m\right)}
\newcommand{\docc}{\left\langle n_{\uparrow} n_{\downarrow} \right\rangle}
\newcommand{\MPI}
{\affiliation{Max-Planck-Institut für Festkörperforschung, Heisenbergstraße 1, 70569 Stuttgart, Germany}}
\newcommand{\Trieste}
{\affiliation{Dipartimento di Fisica, Università di Trieste, Strada Costiera 11, I-34151 Trieste, Italy}}

\begin{document}

\preprint{APS/123-QED}

%\title{[CURRENT TITLE IS REALLY BAD] Influence of nesting and geometric frustration on the applicability of the two-particle self-consistent plus dynamical mean-field theory approach}

\title{When can we trust the TPSC+DMFT approach? Benchmarks and internal consistency checks for the two-dimensional Hubbard model}
%\thanks{A footnote to the article title}

% Authors %
\author{Xaver Landerl\orcidlink{0009-0007-4438-0796}}
\email{xaver.landerl@tugraz.at}
 \affiliation{Institute of Theoretical and Computational Physics, TU Graz, NAWI Graz, Austria}%Lines break automatically or can be forced with \\
\author{Michael Stadtmann\orcidlink{0009-0000-4104-2061}}
%\email{michael.stadtmann@tugraz.at}
 \affiliation{Institute of Theoretical and Computational Physics, TU Graz, NAWI Graz, Austria} 
\author{Michael Meixner\orcidlink{0009-0009-5894-5617}}
%\email{m.meixner@fkf.mpg.de}
\MPI
 \author{\\Hugo U. R. Strand\orcidlink{0000-0002-7263-4403}}
 \affiliation{School of Science and Technology, Örebro University, SE-701 82 Örebro, Sweden}
 \author{Thomas Sch\"afer\orcidlink{0000-0002-1105-5619}}
% \email{THOMAS.SCHAEFER@units.it}
\affiliation{Institute of Theoretical and Computational Physics, TU Graz, NAWI Graz, Austria}
\MPI
\Trieste
\author{Markus Aichhorn\orcidlink{0000-0003-1034-5187}}
\email{aichhorn@tugraz.at}
 \affiliation{Institute of Theoretical and Computational Physics, TU Graz, NAWI Graz, Austria}%Lines break automatically or can be forced with \\

\date{\today}

% Abstract %
\begin{abstract}
We investigate the role of non-local electronic correlations in two-dimensional Hubbard models by combining two complementary many-body approaches: the two-particle self-consistent (TPSC) method and dynamical mean-field theory (DMFT). To this end, we implement TPSC+DMFT using the highly efficient discrete Lehmann frequency representation. We benchmark this approach by comparing to cellular dynamical mean-field (CDMFT) results, for which we employ both continuous-time quantum Monte Carlo and tensor-network-based fork tensor product state impurity solvers. In order to assess the influence of nesting and geometric frustration, we consider the square lattice with and without next-nearest-neighbour hopping, as well as the triangular lattice. For the square lattice, we show that, for sufficiently small interaction strengths, the combined TPSC+DMFT approach quantitatively reproduces our CDMFT benchmark data at exponentially reduced computational scaling, while TPSC alone only captures qualitative trends. On the triangular lattice, TPSC and TPSC+DMFT yield reasonable qualitative agreement with cluster results for non-local self-energies. Based on our numerical results, we propose a phenomenological criterion for the applicability of TPSC-based approaches, which can be evaluated from the TPSC(+DMFT) solution itself and does not require external benchmarks. Our results demonstrate that TPSC+DMFT provides a computationally efficient framework for incorporating non-local correlations beyond DMFT in the weak-to-moderately correlated regime.
\end{abstract}

\maketitle

\section{Introduction}

The interplay between strong electronic correlations and lattice geometries can give rise to some of the most fascinating phenomena in condensed matter physics, including Mott physics and unconventional superconductivity~\cite{Kanoda2011,Menke2024}, frustrated magnetism and quantum spin liquids~\cite{Savary2017,Sachdev1999}, as well as non-Fermi liquid behavior and anomalous quantum critical behavior~\cite{Loehneysen2007,Schaefer2017}. In the given examples, besides correlation effects introduced by the mutual Coulomb interaction of electrons, the lattice geometry considerably influences the emergence of these phenomena by controlling, e.g., the (non-interacting) density of states, the enhancement or suppression of magnetic fluctuations, or the strengths of possible superconducting pairing glues. Despite their importance, understanding these effects from first principles remains a central challenge of contemporary theoretical condensed matter physics, and a variety of complementary numerical and analytical quantum many-body methods have been developed to address it, in particular in the paradigmatic Hubbard model for correlated electrons~\cite{Arovas2022,Qin2022,LeBlanc2015}.

Dynamical mean-field theory (DMFT) provides a non-perturbative treatment of local (quantum) fluctuations by mapping the respective lattice problem onto a quantum impurity model representing a single atomic site in a self-consistently determined dynamical mean field~\cite{metzner_vollhardt_dmft, georges_kotliar_dmft, DMFT_review}. While enormously successful, DMFT neglects non-local correlations, which are crucial in low-dimensional systems and near phase boundaries. One possibility to overcome this limitation is cluster DMFT, such as real space cellular DMFT (CDMFT) and the momentum-space dynamical cluster approximation (DCA)~\cite{Maier2005,cellular_dmft,afm_sc_cuprates_cdmft, center_focused_extrapolation_dmft}. Their commonality is that they treat a finite cluster of lattice sites exactly, while embedding them self-consistently in a dynamical mean-field~\cite{Maier2005, cellular_dmft, afm_sc_cuprates_cdmft, center_focused_extrapolation_dmft}. These methods are controlled numerical approximations in principle, i.e., they reproduce the exact solutions of the problem in the limit of infinite cluster size. However, converging them to the thermodynamic limit is challenging in practice, due to the exponential computational scaling with cluster size~\cite{Meixner2024,MeixnerPhD,Meixner2021}.

A complementary route to capture non-local physics is offered by Feynman-diagrammatic techniques, such as perturbation theory or diagrammatic extensions of DMFT~\cite{Rohringer2018}. Among these, the two-particle self-consistent (TPSC) approach provides a systematic way to incorporate spatial fluctuations through an effective two-particle vertex at comparably low computational cost. The effective vertex is chosen such that certain conservation laws and sum rules are respected at the two-particle level~\cite{spin_charge_fluctuations_vilk_tremblay, destruction_of_fermiliquid_quasiparticles, Vilk_Tremblay_1997, allen2003conservingapproximationsvstwoparticle, Tremblay_2011,Profe2025}.

In this work, aiming at a simultaneous treatment of quantum and spatial correlations, we use the combination of TPSC with DMFT, coined TPSC+DMFT, as proposed by Martin et al.~\cite{DMFT_TPSC_2023}. 
This method has already been applied to the square lattice on the real-frequency axis~\cite{Geng2025}, and as a DMFT extension for non-equilibrium TPSC \cite{Simard_2023}.
There also exist multi-orbital extensions of TPSC~\cite{Zantout_MOTPSC_2021, Profe2025} as well as TPSC+DMFT~\cite{Zantout_MOTPSC+DMFT_2023}, recently applied to the three-band Emery model \cite{Gauvin2024}.

To benchmark TPSC-based methods, and assess in which parameter regimes of the Hubbard model they are applicable, we utilize the above mentioned CDMFT method, which captures important short-range correlations, as a baseline for our benchmarks. We solve the resulting cluster impurity problem using two distinct and complementary numerical methods. The first is continuous-time quantum Monte Carlo (CT-QMC), which provides numerically exact results at finite temperature and serves as the reference solver~\cite{Gull2011}. The second is the fork tensor product state (FTPS) solver, a tensor-network-based method developed to handle multi-orbital problems directly on the real-frequency axis~\cite{Bauernfeind, Bauernfeind_TDVP, Bauernfeind_SrMnO3, FTPS_disorder, Schnait}. Where available, we also compare to numerically exact results from Diagrammatic Monte Carlo (DiagMC, \cite{Prokofev1998,Ferrero2023}).

We apply these frameworks to three distinct two-dimensional lattice models of broad relevance. The first is the square lattice two-dimensional Hubbard model~\cite{hubbard_og_paper, hubbard_og_paper_2, gutzwiller_og_paper, kanamori_og_paper}, which serves as a minimal model for correlated electrons on a bipartite lattice and has been extensively studied in the context of Mott physics~\cite{Schaefer2021,extended_crossover} and high-temperature superconductivity~\cite{Arovas2022,Qin2022,Qin2020}. The second one is the square lattice with an additional next-nearest-neighbor hopping $t'$, which breaks particle-hole symmetry and shifts the van Hove singularity away from half filling, qualitatively altering the competition between magnetic and metallic phases. Crucially for TPSC, whose diagrammatic building block is the non-interacting (``bubble'') susceptibility, this model does not exhibit perfect nesting conditions at half filling~\cite{hofstetter_vollhardt_nesting_suppression, vanhovefillings}. The third lattice is the isotropic triangular lattice, where geometric frustration suppresses magnetic Néel order, already at the level of DMFT~\cite{triangular_benchmark_paper}, and drives the system towards a regime in which non-local fluctuations and unconventional phases are expected to be particularly prominent. Together, these three cases allow us (i) to assess the applicability of the TPSC+DMFT approach across a range of frustration strengths and filling conditions, and (ii) to identify where (short-range) non-local correlations are captured accurately.

This paper is structured as follows: in Sec.~\ref{sec:model} we introduce the Hubbard model on the square and triangular lattice, which we study using the methods DMFT, TPSC, TPSC+DMFT and CDMFT described in Sec.~\ref{sec:methods}. The numerical results for the lattices are presented in Sec.~\ref{sec:results}, and in Sec.~\ref{sec:discussion} we introduce the validity criterion bounding the applicability of the TPSC+DMFT approach. Sec.~\ref{sec:conclusion} is devoted to conclusions.

The numerical data, together with the scripts that produced it, is available under Ref.~\cite{landerl_2026_2dgt9-qq138}. The TPSC-solver was implemented by us and is available as part of the TRIQS application \verb|triqs_tprf|, the Two-Particle Response Function toolbox (TPRF)~\cite{TPRF321}.

\section{Model}\label{sec:model}
In this paper, we consider the single-band Hubbard model~\cite{hubbard_og_paper,Qin2022,Arovas2022}
\begin{equation}
    H = - \sum_{ij\sigma}{t_{ij}c_{i\sigma}^\dagger c_{j\sigma}} + U\sum_{i}{n_{i\uparrow}n_{i\downarrow}}\, ,
\end{equation}
which we investigate in two dimensions, both on the square and triangular lattice.

The square lattice is spanned by the primitive lattice vectors
\begin{equation*}
    \mathbf{a}_1 = a \hat{x}\, , \qquad \mathbf{a}_2 = a \hat{y}\, ,
\end{equation*}
where $a$ is the lattice constant and $\hat{x}$, $\hat{y}$ axial unit vectors. For the remainder of this discussion, we always use $a=1$. We consider both nearest-neighbour hopping $t$ as well as next-nearest-neighbour hopping $t'$. In this case, the dispersion relation becomes
\begin{align}
    \varepsilon(\kvec) = -2t\left(\cos{(k_x)} + \cos{(k_y)}\right) 
    - 4t' \cos{(k_x)} \cos{(k_y)}\,. \nonumber
\end{align}
We set the nearest-neighbour hopping as the unit of energy $t=1$, and measure all energies ($U$, $T=1/\beta$, $t'$, etc.) in this unit. The next-nearest neighbour hopping $t'$ will be used to tune the nesting properties of the square lattice. We consider two cases, $t'=0$ (perfect nesting) as well as $t'=-0.25t$ (frustrated case). We consider the three high-symmetry points within the first Brillouin zone:
\begin{equation*}
    \Gamma = (0,0)\,, \qquad
    M = \left(\pi, \pi\right)\,, \qquad
    X = \left(\pi, 0\right)\,.
\end{equation*}

The triangular lattice is spanned by the primitive lattice vectors
\begin{equation*}
    \mathbf{a}_1 = a \hat{x}\,, \qquad \mathbf{a}_2 = \frac{a}{2}\left(\hat{x} + \sqrt{3}\hat{y}\right)\,.
\end{equation*}
where $a=1$ is the lattice constant. We consider only nearest-neighbour hopping $t$ with the dispersion relation
\begin{equation*}
    \varepsilon(\kvec) = -2t\left( \cos{\left(k_x\right)} + 2\cos{\left(\frac{k_x}{2}\right)} \cos{\left(\frac{\sqrt{3}}{2} k_y\right)} \right)\,.
\end{equation*}
The reciprocal lattice is spanned by
\begin{equation*}
    \mathbf{b}_1 = 2\pi \left(\hat{x} -\frac{1}{\sqrt{3}}\hat{y}\right)\, , \qquad
    \mathbf{b}_2 = \frac{4\pi}{\sqrt{3}}\hat{y}\, ,
\end{equation*}
and we consider the three high-symmetry points within the first Brillouin zone:
\begin{equation*}
    \Gamma = (0,0)\,, \qquad
    M = \left(\pi, \frac{\pi}{\sqrt{3}}\right)\,, \qquad
    K = \left(\frac{4\pi}{3}, 0\right)\,.
\end{equation*}

\section{Methods}\label{sec:methods}
We are using a collection of many-body techniques in this work, all of which we will briefly introduce in this section. Computational details of the methods are given in Appendix~\ref{app:comp}.

\subsection{Dynamical mean-field theory}

Dynamical Mean-Field Theory (DMFT) is a widely used method for calculating properties of strongly correlated electron systems, for an introduction see Ref.~\onlinecite{DMFT_review}. DMFT obtains the electronic self-energy by mapping the Hubbard model onto an effective (single-site) Anderson impurity problem. 

Due to this mapping the Green's function of the impurity model can be written as
\begin{equation}
    G_{\text{imp},\sigma}(\iwn) = \frac{1}{\iwn + \mu - \Delta(\iwn) - \Sigma_{\text{imp},\sigma}(\iwn)}\, ,
\end{equation}
with the hybridization function $\Delta(\iwn)$ and impurity self energy $\Sigma_\text{imp}(i\omega_n)$ being functions of the fermionic Matsubara frequency $\omega_n = \frac{\pi}{\beta}(2n +1)$, where $\beta$ is the inverse temperature. We demand that this impurity Green's function has to be equal to the local Green's function of the Hubbard Model,
\begin{equation}
    G_{\text{loc},\sigma}(\iwn) = \frac{1}{N}\sum_{\kvec}{\frac{1}{\iwn + \mu - \varepsilon(\kvec) - \Sigma_\sigma\garg}}\, .
\end{equation}
These two equations can be solved self-consistently if we impose the approximation
\begin{eqnarray}
    \label{eq:DMFT_approximation}
    \Sigma_\sigma\garg \approx \Sigma_{\text{imp},\sigma}(\iwn)\, .
\end{eqnarray}
Hence, non-local contributions to the self-energy are neglected.
We want to stress that we calculate the DMFT-solutions in the paramagnetically restricted phase.

\textit{Spatial} correlations can be taken into account within the DMFT framework by its diagrammatic~\cite{Rohringer2018} or cluster~\cite{Maier2005} extensions. In this work, in order to be able to compare to numerically controlled results, we employ the cellular dynamical mean-field theory (CDMFT~\cite{cellular_dmft,afm_sc_cuprates_cdmft}) in real space, which reproduces the exact solution of the Hubbard model in the limit of infinite cluster size, $N_c \rightarrow \infty$. Due to finite computational resources we will restrict ourselves to clusters with $N_c=6 \times 6$ for square lattice calculations and $N_c=3$ on the triangular lattice, respectively. Computational details can be found in Appendix~\ref{app:cdmft}.

\subsection{The two-particle self-consistent approach}
\label{sec:tpsc}
The two-particle self-consistent (TPSC) approach~\cite{Vilk_Tremblay_1997, allen2003conservingapproximationsvstwoparticle, Tremblay_2011}, originally introduced by Vilk and Tremblay, is a non-perturbative method that satisfies several exact relations, such as the conservation laws for spin and charge, the Mermin-Wagner theorem and the Pauli principle. The conservation laws are used to determine values for the effective static spin and charge scattering vertices $U_{\text{sp}}$ and $U_{\text{ch}}$, respectively.

The spin ($\chi_\text{sp}$) and charge ($\chi_\text{ch}$) susceptibilities are related to the vertices through the (random phase approximation (RPA)-like) Bethe-Salpeter equations
\begin{align}
    \label{eq:tpsc_susceptibilities}
    \chi_\text{sp}\gargbos &= \frac{\chi_0\gargbos}{1 - \frac{U_\text{sp}}{2} \chi_0\gargbos} \, , \\
    \chi_\text{ch}\gargbos &= \frac{\chi_0\gargbos}{1 + \frac{U_\text{ch}}{2} \chi_0\gargbos} \, ,
\end{align}
with bosonic Matsubara frequencies, $\Omega_m = \frac{2\pi}{\beta}m$.

The non-interacting susceptibility $\chi_0$ is obtained as the generalized ``bubble'' convolution of two single-particle Green's functions:
\begin{multline}
    \chi_0\gargbos = \nonumber \\  -2 \frac{T}{N}\sum_{\kvec,\iwn} {G_{0,\sigma}\garg
    G_{0,\sigma}\left(\kvec + \qvec, \iwn + \mathrm{i}\Omega_m\right)}\,,
\end{multline}
with the non-interacting Green's function
\begin{equation}
    G_{0,\sigma}\garg = \left[ \iwn + \mu - \varepsilon(\kvec)\right]^{-1}\, ,
\end{equation}
where $\varepsilon(\kvec)$ is the dispersion of the Hubbard model \footnote{Note that the Green's function entering the bubble in general should be the Hartree-Fock Green's function, in order to be thermodynamically consistent with the RPA ansätze of TPSC. In the case of the single band Hubbard model studied here this term is absorbed in the chemical potential. We stress that this is generally not possible in multi-orbital Hubbard models.}.
The chemical potential $\mu$ is adjusted such that it leads to the desired density $n$.
The renormalized interaction vertices $U_\text{sp}$ and $U_\text{ch}$ are chosen such that the sum rules
\begin{align}
    \label{eq:tpsc_spin_sum_rule}
    \frac{T}{N}\sum_{\qvec,\mathrm{i}\Omega_m}{\chi_\text{sp}\gargbos} &= n - 2\docc\, ,  \\
    \label{eq:tpsc_charge_sum_rule}
    \frac{T}{N}\sum_{\qvec,\mathrm{i}\Omega_m}{\chi_\text{ch}\gargbos} &= n + 2\docc - n^2 
\end{align}
are fulfilled. Evidently, in order to solve these equations, the double occupancy $\docc$ must be known. However, in RPA-like formalisms, this quantity cannot be calculated inherently. Hence, TPSC makes the ansatz
\begin{equation}
    \label{tpsc_ansatz}
    \docc = \frac{U_\text{sp}}{U} \left\langle n_{\uparrow} \right\rangle \left\langle n_{\downarrow} \right\rangle\, .
\end{equation}
Given the spin and charge susceptibilities ($\chi_\text{sp}$ and $\chi_\text{ch}$), the TPSC approximation of the self-energy is given by
\begin{multline}
\label{eq:sigma_2_tpsc}
    \Sigma^\text{TPSC}_{\sigma}\garg = U \left\langle n_{-\sigma}\right\rangle \\
    + \frac{U}{8}\frac{T}{N}\sum_{\qvec, \mathrm{i}\Omega_m}{
    V\gargbos G_{0,\sigma}(\kvec+\qvec, \iwn+\mathrm{i}\Omega_m)
    }
\end{multline}
where the first term is the Hartree-Fock contribution,
\begin{equation}
    V\gargbos = 3U_\text{sp}\chi_\text{sp}\gargbos + U_\text{ch}\chi_\text{ch}\gargbos\,,
\end{equation}
and the combined factor of $3/8$ ensures spin rotational invariance by accounting for the relative contributions of longitudinal and transverse spin fluctuations~\cite{Moukouri2000}.

\subsection{TPSC+DMFT}
\label{sec:single_shot_DMFT_TPSC}
As described in~\cite{Vilk_Tremblay_1997}, the TPSC-ansatz of Eq.~\eqref{tpsc_ansatz} fails at half-filling at low temperatures. It is, therefore, desirable to instead obtain the double occupancy from a more sophisticated method, such as DMFT. This approach, coined TPSC+DMFT, is described and benchmarked for the square lattice in~\cite{DMFT_TPSC_2023}.

\begin{figure*}[t]
    \centering
    \includegraphics[width=0.95\linewidth]{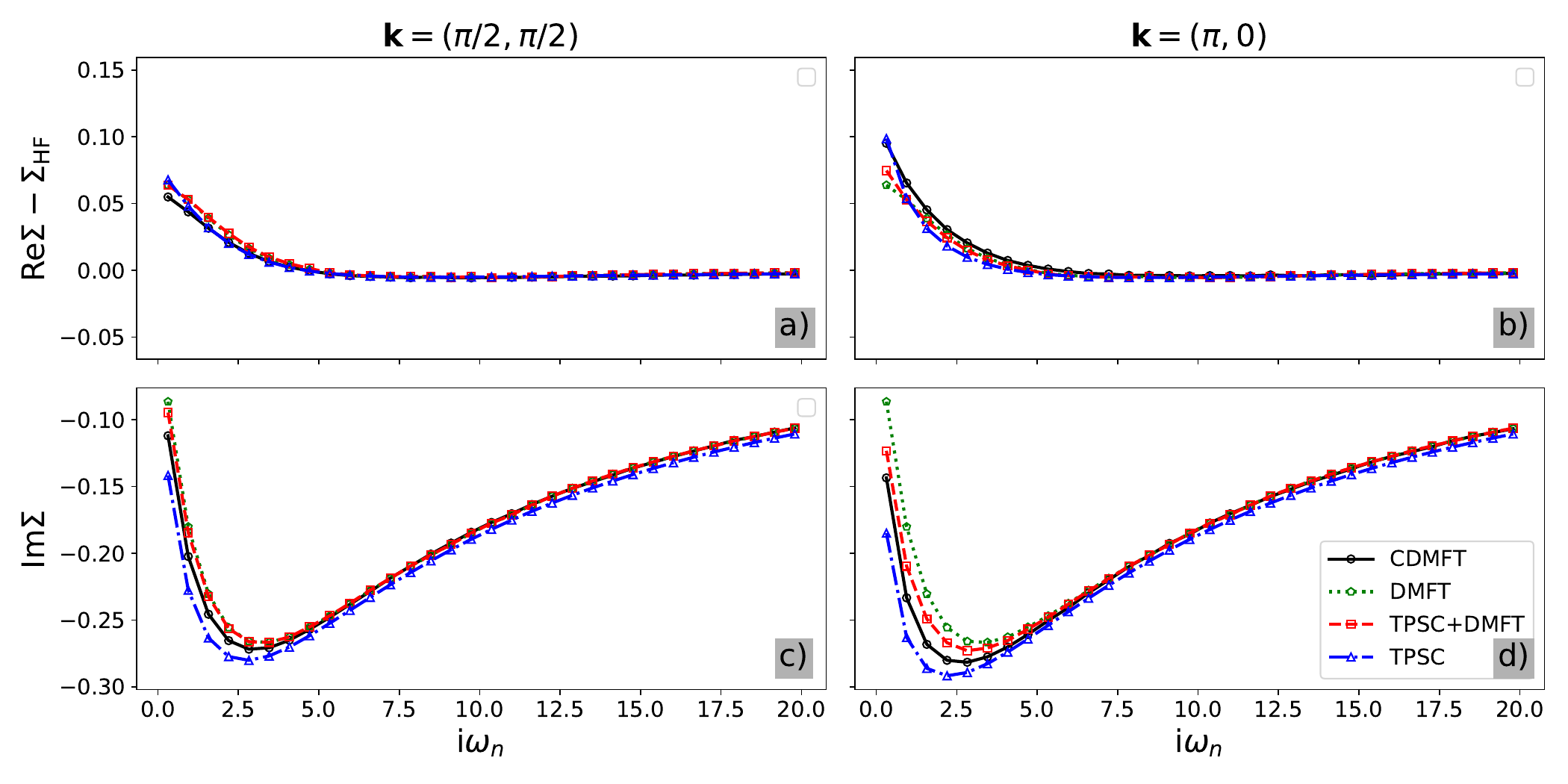}
    \caption{Self-energy $\Sigma(i\omega_n, \mathbf{k})$ of the half-filled nesting-free square lattice ($t' = -0.25t$), at the nodal ($\mathbf{k} = (\pi/2, \pi/2)$) [panels a) and c)] and antinodal ($\mathbf{k} = (\pi, 0)$) [panels b) and d)] k-points, as a function of Matsubara frequency at $\beta=10$, $U=3$. Note that the Hartree term $\Sigma_{\text{HF}, \sigma} = U\langle n_{-\sigma} \rangle = U/2$ has been subtracted from the real part.}
    \label{fig:sigma_square_non_nesting}
\end{figure*}

In its workflow, initially, we perform a DMFT calculation, during which we obtain both the double occupancy $\docc$ as well as the DMFT self-energy $\Sigma^\text{DMFT}(\iwn)$.

Next, a TPSC calculation is performed, which proceeds as described in Sec.~\ref{sec:tpsc}, except that instead of using Eq.~\eqref{tpsc_ansatz}, we substitute the double occupancy obtained from DMFT in the right-hand sides of the sum rules Eqs.~\eqref{eq:tpsc_spin_sum_rule} and \eqref{eq:tpsc_charge_sum_rule}.

Finally, we replace the local contribution to the TPSC self-energy by the DMFT self-energy, i.e., we calculate~\cite{DMFT_TPSC_2023}
\begin{multline}
    \Sigma^\text{TPSC+DMFT}_\sigma\garg = \Sigma_\sigma^\text{DMFT}(\iwn) \\ +
    \Sigma_\sigma^\text{TPSC}\garg - \frac{1}{N}\sum_{\kvec}{\Sigma_\sigma^\text{TPSC}\garg}\,.
\label{eq:sigma_double_counting}
\end{multline}

In this sense, TPSC adds non-local corrections to the otherwise purely local DMFT result. Note that the last term in Eq.~\eqref{eq:sigma_double_counting} is equivalent to the equation of motion Eq.~\eqref{eq:sigma_2_tpsc} with all quantities replaced by their respective local counterparts.

\section{Results}\label{sec:results}

\subsection{Square lattice}

We first consider the half-filled square lattice, with a nearest-neighbor-hopping $t=1$, at $\beta=10$ and $U=3$, i.e., at weak-to-intermediate coupling and intermediate-to-low temperature~\cite{extended_crossover}. We calculate the self-energy at two representative points in the first Brillouin zone: the nodal $\mathbf{k}=(\pi/2, \pi/2)$, as well as at the antinodal $\mathbf{k}=(\pi, 0)$ point. We do this using four different methods: CDMFT (on a cluster with $N_c=6\times 6$ sites), single-site DMFT ($N_c=1$), TPSC+DMFT and TPSC. The CDMFT data, which is expected to be closest to the exact result, serves as a benchmark  for TPSC(+DMFT).

We consider two distinct cases: with and without perfect Fermi surface nesting.

\begin{figure*}[ht]
    \includegraphics[width=0.95\linewidth]{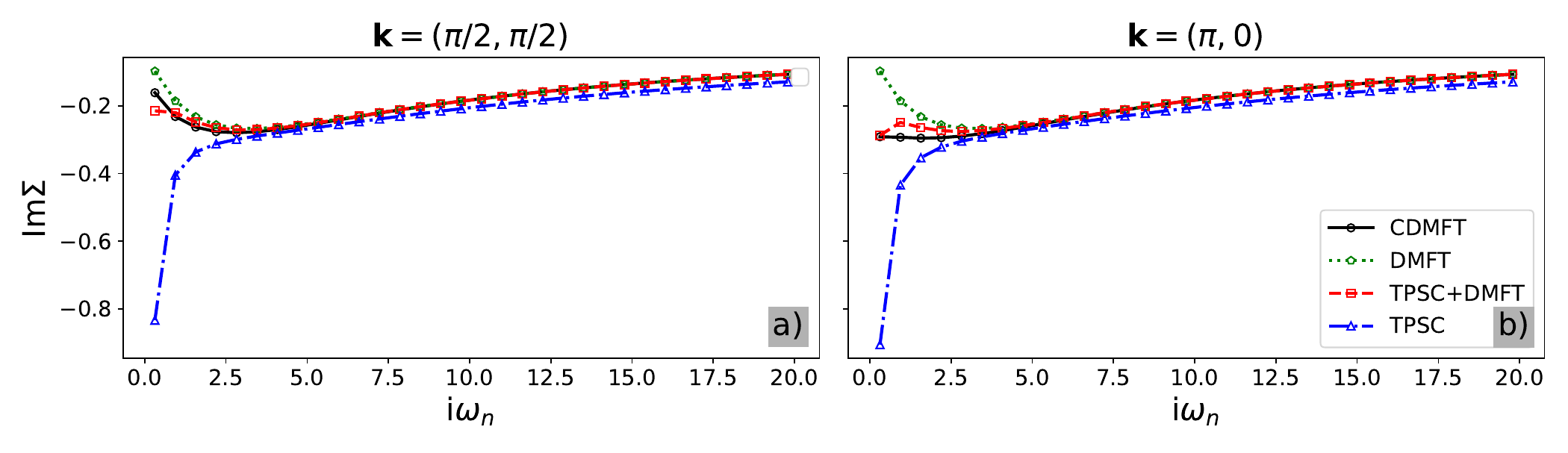}
    \caption{Imaginary part of the self-energy $\Sigma(i\omega_n, \mathbf{k})$ of the half-filled perfectly-nested square lattice ($t' = 0$), at the nodal ($\mathbf{k} = (\pi/2, \pi/2)$) [panel a)] and antinodal ($\mathbf{k} = (\pi, 0)$) [panel b)] k-points, at $\beta=10$, $U=3$.
    The real part (beyond the Hartree contribution) vanishes due to particle-hole symmetry, $\textrm{Re}[\Sigma] - \Sigma_{\textrm{HF}} = 0$.}
    \label{fig:sigma_square_nesting}
\end{figure*}

\subsubsection{Self-energies}

In the generic case without perfect Fermi surface nesting we have used a next-nearest-neighbor-hopping $t'=-0.25t$ to break particle-hole symmetry. 
We observe good agreement between all four methods, in both real and imaginary parts of the self-energy. Both TPSC and TPSC+DMFT exhibit momentum-dependent behavior, which is absent in the DMFT solution by construction.
In particular, they show enhanced scattering rates at low energies.

We especially observe excellent numerical agreement between the TPSC+DMFT- and the CDMFT-result, except at low frequencies where small deviations become visible, as can be seen clearly in Fig.~\ref{fig:sigma_square_non_nesting}.
The (very cheap) TPSC result (blue dashed-dotted) also agrees qualitatively, but falls short in quantitative comparison. The deviation of the high-frequency asymptotics, on the other hand, is remedied at large frequencies (not shown).

We want to stress here that the computational cost of TPSC+DMFT is the same as for a standard DMFT calculation, whereas CDMFT, especially for cluster sizes as large as $N_c=6\times 6$, is much more expensive since the computation scales exponentially with $N_c$.

The situation changes somewhat in the case with perfect Fermi-surface nesting, where $t'=0$. First, the real part of the self-energy (except for the Hartree contribution) vanishes due to particle-hole symmetry. Next, we observe a more pronounced momentum-dependence of the self-energy computed from CDMFT. If we again treat this as the benchmark value, we see that in this case, both DMFT and TPSC fall short even qualitatively: Whereas DMFT cannot reproduce the momentum dependence of the self-energy, we see a diverging behavior at low frequencies in the TPSC result towards zero frequency. This is because in this situation, the model has a (zero temperature) antiferromagnetic ground state for every interaction strength. In particular, at $U=0$, the static susceptibility at the antiferromagnetic wave-vector $\mathbf{Q} = (\pi,\pi)$ diverges quadratically logarithmically when $T\rightarrow0$:
\begin{equation}
    \chi_0(\mathbf{Q},\mathrm{i}\Omega_m=0) \propto \left[\ln{\frac{T}{t}}\right]^2\, .
\end{equation}
At $T>0$, $\chi_0(\mathbf{Q},0)$ remains finite but peaked around $\mathbf{Q}$~\cite{hirsch_1990}, which causes the diverging behavior of the self-energy.

The self-energy calculated from TPSC+DMFT seems to correct both flaws: it adds momentum-dependence to the DMFT result, while avoiding the strong divergence towards zero frequency that TPSC exhibits. Overall, we find very good numerical agreement of the TPSC+DMFT data with the CDMFT reference, except for small deviations at low frequencies, as can be seen in Fig.~\ref{fig:sigma_square_nesting}.

\begin{figure*}[t]
    \centering
    \includegraphics[width=\linewidth]{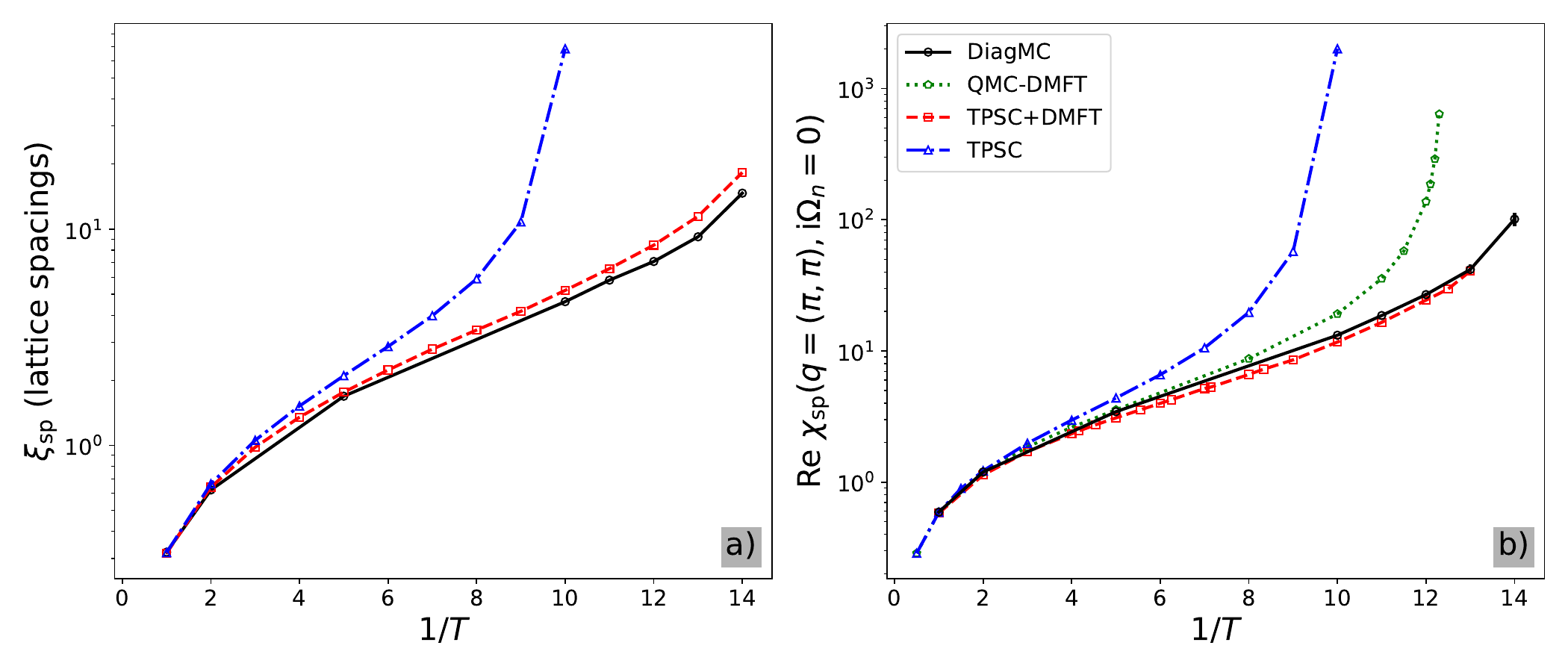}
    \caption{Inverse temperature dependence of the magnetic correlation length $\xi_\text{sp}$ [panel a)] and the static spin susceptibility at the antiferromagnetic wave-vector $\mathbf{Q}=(\pi,\pi)$ [panel b)] on the half-filled nested square lattice at $U=2$, calculated from Eq.~\eqref{eq:magnetic_correlation_length} with TPSC (blue) and TPSC+DMFT (red). The QMC-DMFT (green) and DiagMC (black), respectively,  reference data are taken from Ref.~\cite{Schaefer2021}.}
    \label{fig:magnetic_correlation_length}
\end{figure*}

As the TPSC method fulfills the Mermin-Wagner theorem~\cite{Mermin1966,Vilk_Tremblay_1997}, it does not allow for magnetic order at finite temperatures. However, as already stated, the half-filled, square lattice model with nearest neighbour hopping only exhibits long-range order at $T=0$, which induces  a crossover temperature $T_X$ below which the magnetic correlation length grows exponentially with decreasing temperature~\cite{Chakravarty1989, Hasenfratz1991, Schaefer2021}: 
\begin{equation}
    \xi \propto \exp{\left(\frac{\Xi}{T}\right)}\,.
\end{equation}
Here, $\Xi$ plays the role of a spin stiffness. It was shown~\cite{Dare1996} that TPSC reproduces this behavior, with $\Xi = \pi\tilde{\sigma}^2\xi_0^2 U_\mathrm{sp}$, which is an energy scale set by the spin vertex $U_\mathrm{sp}$, the bare correlation length $\xi_0$, defined by $\xi_0^2 = -\frac{1}{2\chi_0(\mathbf{Q})}\frac{\partial^2\chi_0(\mathbf{q})}{\partial q_x^2}\big|_{\mathbf{q}=\mathbf{Q}}$, and the part $\tilde{\sigma}^2$ of the local-moment sum rule $n - 2\langle n_\uparrow n_\downarrow\rangle$ carried by the classical ($\mathrm{i}\nu_m=0$, $\mathbf{q}\approx\mathbf{Q}$) fluctuations~\cite{Vilk_Tremblay_1997}.

In this so-called \textit{renormalized classical regime} below $T_X$ the magnetic correlation length becomes larger than the thermal de-Broglie wave length, and the spin susceptibility has a strong maximum at the antiferromagnetic wave vector $\mathbf{Q}=(\pi,\pi)$. In this regime, the most important contributions to the sum in the self-energy formula Eq.~\eqref{eq:sigma_2_tpsc} stem from $\mathrm{i}\Omega_m=0$ and $\left|\mathbf{q}-\mathbf{Q}\right|\ll 1$, i.e., the thermal contributions. In two dimensions, the imaginary part of the self-energy at $\omega=0$ and at the Fermi wave-vector $\mathbf{k}_F$ can be written as~\cite{Vilk_Tremblay_1997}:
\begin{equation}
    \text{Im }{\Sigma(\mathbf{k}_F,0)} \propto
    T\int{\mathrm{d}q_\perp \frac{1}{q_\perp^2 + \xi^{-2}}} \propto
    T\xi\, ,
\end{equation}
which differs from the Fermi liquid behavior $\text{Im }{\Sigma(\mathbf{k}_F,0)}\propto T^2$. The quasi-particles that exist at higher temperatures are destroyed by critical fluctuations as soon as the renormalized quasi-classical regime is entered,  leading to a (weak coupling) pseudogap in the single-particle spectrum~\cite{Vilk_Tremblay_1997,Schaefer2021}. Because the magnetic correlation length diverges exponentially for $T\rightarrow0$, so does the imaginary part of the self-energy.
For $T<T_X$, the imaginary part of the TPSC self-energy at the Fermi surface becomes very large, as is seen in Fig.~\ref{fig:sigma_square_nesting}~\cite{Vilk_Tremblay_1997,Tremblay_2011}.

Again, we observe excellent agreement between the methods used except at low frequencies. There, the TPSC result displays divergent behavior. This is due to the fact that the TPSC-self-energy is based on the bare susceptibility, which has a large divergence at $\omega=0$ due to perfect nesting. This behavior is inherited by the TPSC+DMFT result, albeit much reduced; the fact that this behavior is not visible in the CDMFT solution suggests that at this temperature, the magnetic correlation length already exceeds the cluster size.

\subsubsection{Magnetic correlations}

In order to analyze the magnetic properties of our results, we calculate the dependence of the static spin susceptibility at the antiferromagnetic wave vector $\mathbf{Q} = (\pi,\pi)$ as well as the magnetic correlation length $\xi_\text{sp}$ in TPSC and TPSC+DMFT, on the half-filled nested square lattice at $U=2$, and compare with numerically exact DiagMC  data from Ref.~\cite{Schaefer2021}. We obtain the magnetic correlation length $\xi_\text{sp}$ by expanding the inverse static susceptibility $1/\chi_i(\mathbf{q}) \equiv 1/\chi_i(\mathbf{q},\inm=0)$ around its minimum at $\mathbf{Q}$,
\begin{equation}
    \label{eq:static_chi_expansion_Q}
    \frac{1}{\chi_i(\mathbf{q})} \approx \frac{1}{\chi_i(\mathbf{Q})} + c_i\left|\mathbf{q} - \mathbf{Q}\right|^2,
\end{equation}
with $i\in\left\{0,\text{sp}\right\}$. The $C_4$ symmetry around $\mathbf{Q}$ makes the quadratic term isotropic, so that
\begin{equation}
    c_i = \frac{1}{2}\frac{\partial^2}{\partial q_x^2} \frac{1}{\chi_i(\mathbf{q})}\bigg\rvert_{\mathbf{q}=\mathbf{Q}} =
    -\frac{1}{2\chi_i(\mathbf{Q})^2} \frac{\partial^2\chi_i(\mathbf{q})}{\partial q_x^2}\bigg\rvert_{\mathbf{q}=\mathbf{Q}},
\end{equation}
where the second equality uses $\partial_{q_x}\chi_i\rvert_{\mathbf{Q}} = 0$. In both TPSC and TPSC+DMFT, $\chi_\text{sp}$ and $\chi_0$ are related by
\begin{equation}
    \frac{1}{\chi_\text{sp}(\mathbf{q})} = \frac{1}{\chi_0(\mathbf{q})} - \frac{U_\text{sp}}{2},
\end{equation}
i.e., their inverses differ only by a $\mathbf{q}$-independent constant. The two curvatures are therefore equal, $c_0 = c_\text{sp} \equiv c$. Inverting Eq.~\eqref{eq:static_chi_expansion_Q} yields the Ornstein--Zernike form
\begin{equation}
    \chi_i(\mathbf{q}) \approx \frac{1/c}{\left|\mathbf{q}-\mathbf{Q}\right|^2 + \xi_i^{-2}},
    \qquad
    \xi_i^2 = c\,\chi_i(\mathbf{Q}),
\end{equation}
which leads to
\begin{equation}
\label{eq:magnetic_correlation_length}
    \xi_\text{sp}^2 = \xi_0^2 \frac{\chi_\text{sp}(\mathbf{Q})}{\chi_0(\mathbf{Q})}, \qquad
    \xi_0^2 = -\frac{1}{2\chi_0(\mathbf{Q})}\frac{\partial^2\chi_0(\mathbf{q})}{\partial q_x^2}\bigg\rvert_{\mathbf{q}=\mathbf{Q}}.
\end{equation}
Both $\chi_i(\mathbf{Q})$ and the curvature of $\chi_0$ are directly accessible from the TPSC and TPSC+DMFT solutions, so no fit to the full Ornstein--Zernike form is needed.

\begin{figure*}[t]
    \centering
    \includegraphics[width=0.95\linewidth]{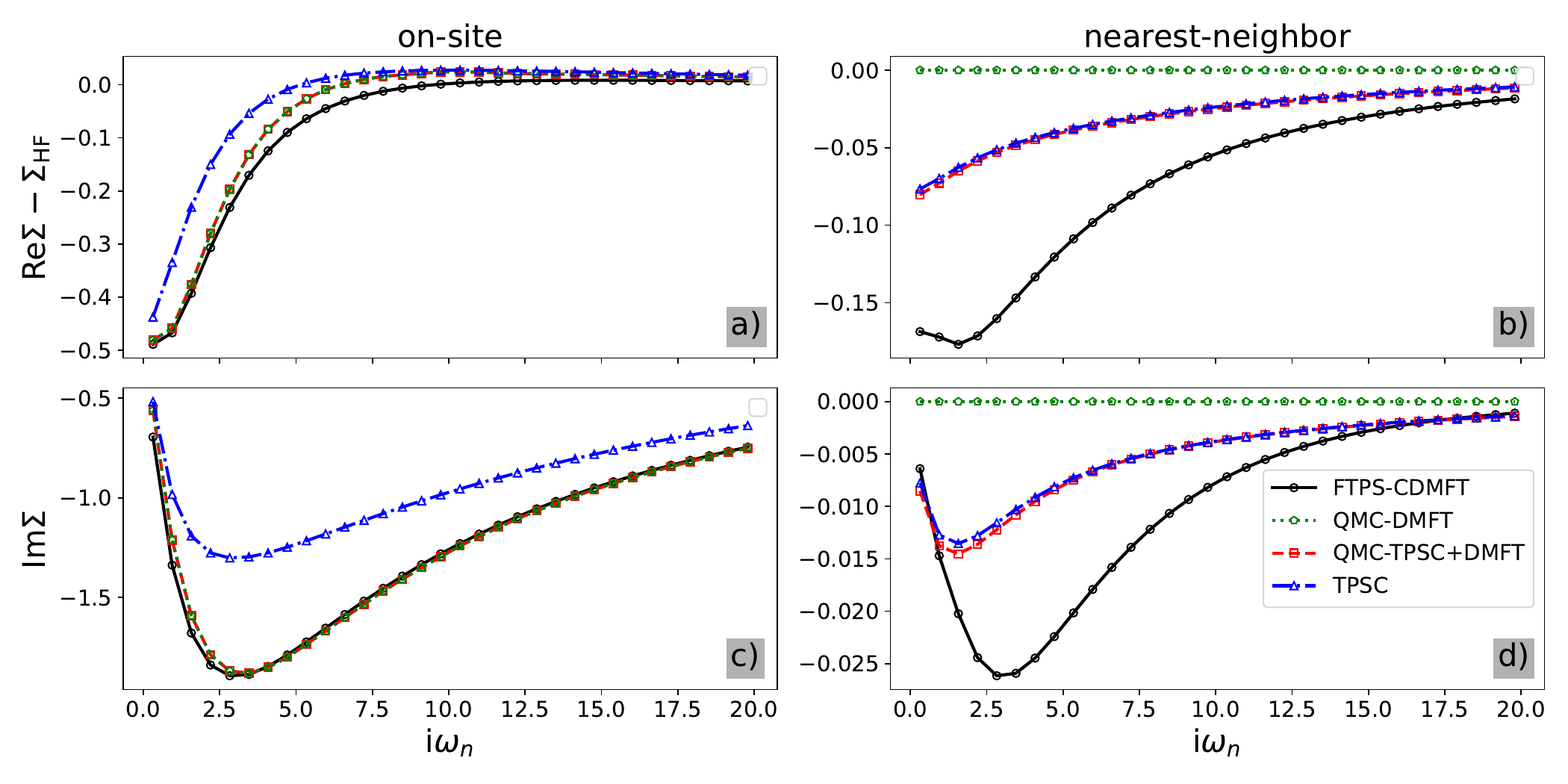}
    \caption{Real [a), b)] and imaginary [c), d)] parts of the self-energy on the isotropic triangular lattice with nearest-neighbor hopping at $\beta = 10$ and $U = 8$. For the single-site DMFT calculations we use a continuous-time quantum Monte Carlo (CT-SEG) impurity solver; the CDMFT calculations use a fork tensor product state (FTPS) solver on a three-site triangular cluster. Left [a), c)]: local component; right [b), d)]: nearest-neighbor (nn) component. The Hartree term $\Sigma_\text{HF}$ has been subtracted.}
    \label{fig:ftps_self_energies}
\end{figure*}

We observe that the correlation length calculated from TPSC grows far too rapidly at low temperatures in comparison to the benchmark data: Indeed, it grows exponentially at low temperatures, as a consequence of which it is difficult to converge the TPSC-result w.r.t. the $\mathbf{k}$-grid at low temperatures. This is because of the TPSC-ansatz, Eq.~\eqref{tpsc_ansatz}, which becomes unphysical at low temperatures~\cite{Vilk_Tremblay_1997}. 
Obtaining the double occupancy from DMFT instead of the ansatz rectifies this: Here we find that the value obtained from TPSC+DMFT agrees almost quantitatively with the numerically exact DiagMC data, see Fig.~\ref{fig:magnetic_correlation_length}, panel a).

Similarly, the static spin susceptibility at $\mathbf{Q}=(\pi,\pi)$ calculated from TPSC grows far too rapidly with decreasing temperature w.r.t. single-site DMFT and DiagMC results from Ref.~\cite{Schaefer2021}. 
The DMFT susceptibility diverges at non-zero temperatures, in violation of the Mermin--Wagner theorem. This is cured by TPSC+DMFT: the local spin sum rule keeps $\chi_\text{sp}(\mathbf{Q})$ finite at all $T>0$. 
Finally, we again observe that TPSC+DMFT agrees almost quantitatively with the DiagMC benchmark, see Fig.~\ref{fig:magnetic_correlation_length}, panel b).

In summary, our findings show that in the low- to intermediate-coupling regime, the TPSC+DMFT method yields accurate results for self-energies and susceptibilities alike, at a far cheaper cost than more sophisticated methods.

\subsection{Triangular lattice}

We have seen in the previous section that the degrees of applicability of the TPSC methods are distinctly different, depending on whether there is perfect nesting on the square lattice ($t'=0$) or not ($t'=-0.25t$). To see whether this behavior is specific to the square lattice, we turn to a different lattice structure, where perfect nesting is absent: the triangular lattice. The underlying lattice structure and basis vectors have already been introduced in Sec.~\ref{sec:model}.

As before, we do so by using the same four different methods: CDMFT, single-site DMFT, TPSC+DMFT, as well as plain TPSC. For the CDMFT calculation, we consider a $3$-site triangular cluster. 
Because the triangular lattice is non-bipartite, a quantum Monte Carlo simulation of the problem carries high computational costs due to strong fermionic sign problems. We therefore solve the impurity problem using the fork-tensor product state (FTPS) solver for the benchmark calculations, which is not stochastic and completely bypasses the sign problem. Another potential advantage of the FTPS solver is that it gives, in principle, direct access to real-frequency observables, such as spectral functions.

We perform calculations at the same inverse temperature as on the square lattice, $\beta=10$, and use a relatively large interaction value $U=8$. 
There are two reasons for that: On the one hand, we want to push the method towards the metal-insulator phase transition in this model, which is supposed to happen around $U\approx 9.5$~\cite{triangular_benchmark_paper,Downey2023}. On the other hand, FTPS was found to struggle with low coupling values. $U=8$ is, therefore, a compromise: high enough for FTPS to work, and low enough to avoid the Mott transition, where we can still expect (qualitatively) correct behavior of the TPSC solution.

\begin{figure*}
    \centering
    \includegraphics[width=0.95\linewidth]{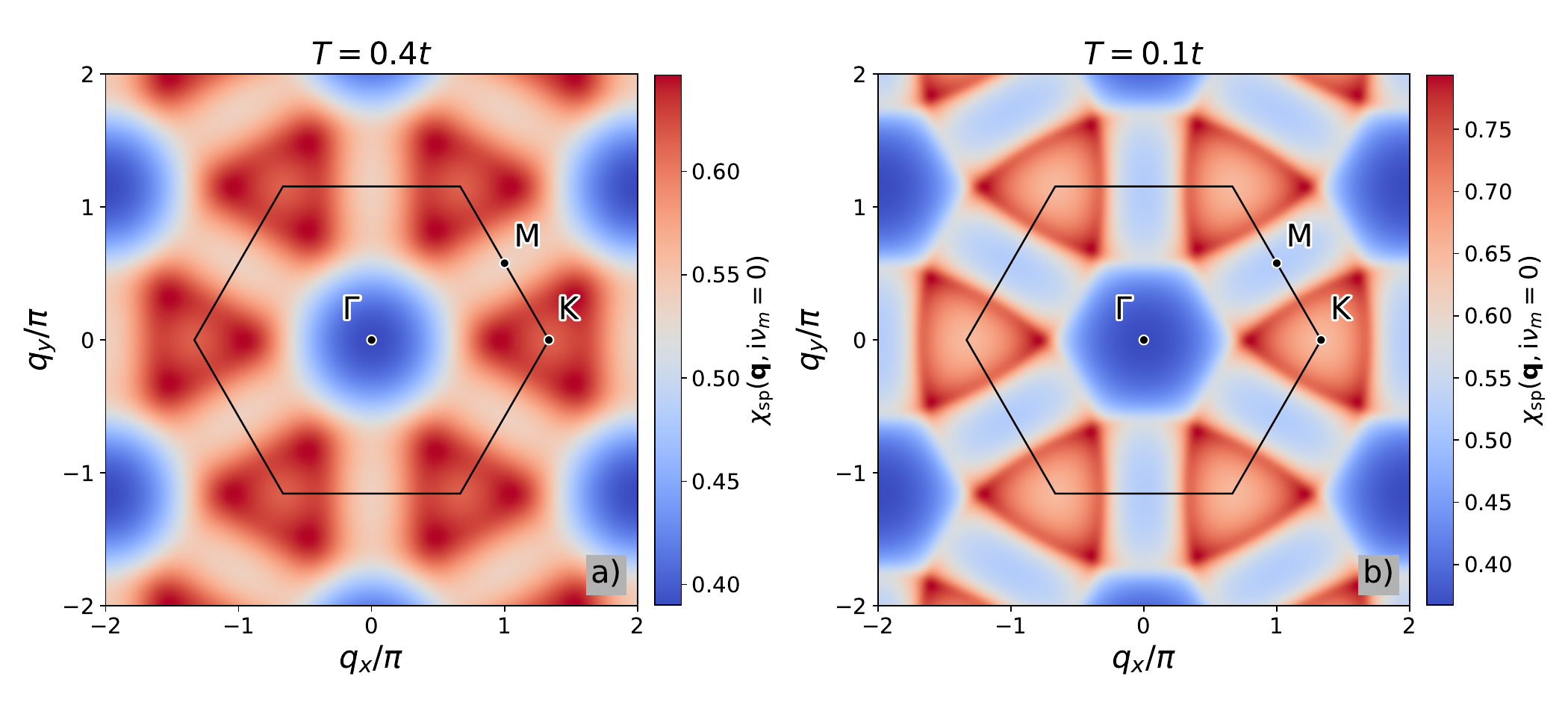}
    \caption{Momentum dependence of the static spin susceptibilities $\chi_\text{sp}(\mathbf{q},\inm=0)$ calculated from TPSC for the triangular lattice with nearest-neighbor hopping at half-filling, with $U=2$ and $T=0.4$ [panel a)] and $T=0.1$ [panel b)]. We see that the features, i.e., maxima at incommensurate wave-vectors centered around the $K$-point, are qualitatively similar, and that they become more pronounced at lower temperatures.}
    \label{fig:susceptibilities_U2}
\end{figure*}

In contrast to the square lattice, where we calculated the self-energy in reciprocal space, for the triangular lattice we switch to real space and calculate the local as well as the nearest-neighbor contributions to the self-energy.  At this point we want to stress that, additionally to the objective of benchmarking TPSC+DMFT, this was also a feasibility test for a real-space variant of the FTPS method, which originally was formulated only for multiorbital systems, where off-diagonal hybridizations between orbitals are absent or at least weak. In a real-space variant, the hybridization is naturally given by the intersite hopping, and is, thus, not small. We found that the method works well for 3-site clusters, but is already infeasible for the square lattice 4-site cluster, since the entanglement inside the cluster is large and the problem of truncated weight in the tensor network formalisms becomes too severe. More details on this solver are given in Appendix~\ref{sec:appendix_FTPS}. 

For the single-site DMFT calculations in TPSC+DMFT, we again used the same QMC algorithm as in the previous section on the square lattice, in order to keep the TPSC+DMFT workflow consistent. This is doable even for the triangular lattice because a single-site, single-orbital impurity problem cannot experience a sign problem with the CT-SEG solver used here  \cite{Werner:2006rt,Gull2011}.

\subsubsection{Self-energies}

The local contribution to the TPSC+DMFT self-energy is equal to the single-site DMFT self-energy by definition. We observe even quantitatively good agreement between the single-site DMFT- and the CDMFT-result, while the TPSC-result, while displaying qualitatively similar behavior is quantitatively off by a factor of about $1.5$--$2$ in the imaginary part, while the real part shows closer agreement with the CDMFT-data; see Fig.~\ref{fig:ftps_self_energies}, panels a) and c).

The nearest-neighbor component of the self-energy calculated from single-site DMFT vanishes by definition; the self-energies calculated from both the TPSC and TPSC+DMFT are quantitatively similar and show the same qualitative behavior as the CDMFT-solution, while being off by a factor of about $1.5$--$2$ in real and imaginary part; see Fig.~\ref{fig:ftps_self_energies}, panels b) and d).

\subsubsection{Spin susceptibility}

For investigating the origin of the non-local contributions to the self-energies, we examine the momentum-dependence of the static magnetic susceptibility $\chi_\text{sp}(\mathbf{q},\inm=0)$ calculated from TPSC at $U=2$ for $\beta=2.5$ and $\beta=10$. 
We see that the main contribution comes from  $\mathbf{k}$-points centered around $\mathbf{k}=K$ at the boundary of the first Brillouin zone, see Fig.~\ref{fig:susceptibilities_U2}.
The $K$-point, thereby, corresponds to spin fluctuations of 120$^\circ$ modulation, identical to the ground state of the half-filled Heisenberg model on the isotropic triangular lattice~\cite{Singh1992,Bernu1994,Capriotti1999}, in agreement with strong-coupling Hubbard model calculations~\cite{Szasz2020,triangular_benchmark_paper}. Hence, the dominant fluctuations in this regime are \textit{incommensurate} fluctuations. For both temperatures, these overall features are similar, and they become more pronounced at lower temperatures. 

For values of the interaction strength up to $U=8$ (not shown), we observe good qualitative and even passable quantitative agreement with the static magnetic susceptibility computed from BSE-DMFT in Ref.~\cite{triangular_benchmark_paper}.

Consistent with their findings, we also observe that the maximum value of static spin susceptibility increases as $U$ increases. The DMFT calculation, however, predicts a transition to a magnetically ordered state at $U=9.5$, at which point the susceptibility diverges at $\mathbf{k}=K$ at temperatures lower than $T=0.1$. Since TPSC fulfils the Mermin-Wagner theorem, we, by construction, do not observe this transition with TPSC.

\section{Discussion}\label{sec:discussion}

\subsection{Validity Criterion}

Within TPSC, the exact Galitskii-Migdal sum rule \cite{Galitskii1958} 
\begin{equation}
\label{eq:gm_sumrule}
    \frac{T}{N}\sum_{\mathbf{k},n}\Sigma_\sigma\garg G_\sigma\garg\, e^{-\mathrm{i}\omega_n 0^-} = U\docc
\end{equation}
is satisfied exactly only if the non-interacting Green's function $G_{0,\sigma}$ is used on the left-hand side. With
the dressed Green's function $G_\sigma = (G_{0,\sigma}^{-1} - \Sigma_\sigma)^{-1}$, it is violated. For TPSC, the RHS gas to be evaluated from the TPSC-ansatz, while for TPSC+DMFT the double occupancy comes from DMFT. Vilk and
Tremblay~\cite{Vilk_Tremblay_1997} suggested using the size of this violation as an internal check of the consistency
between one- and two-particle quantities. They found that for $U<4t$, and $n$ and $T$ not too deep in the
renormalized classical regime, the two sides differ by at most 15\%, which can be taken as a heuristic estimate of the
accuracy of the method.

Here, we propose combining this estimate with a more quantitative criterion. We start from the TPSC ansatz, which in the paramagnetic case
($\langle n_\sigma \rangle = n/2$) reads
\begin{equation}
    U_\text{sp} = \frac{4U\docc}{n^2}\,.
\end{equation}
Differentiating with respect to $U$ (and multiplying with $U/U_{\text{sp}}$) gives
\begin{multline}
\label{eq:eta_def}
    \frac{U}{U_\text{sp}}\frac{d U_\text{sp}}{d U} = 1 + \frac{U}{\docc}\frac{d\docc}{dU} 
    \\
    = \frac{d \ln( U \docc)}{d\ln U}
    \eqqcolon \eta \, .
\end{multline}
The right-hand side defines $\eta$ for any method that provides $\docc$ as a function of $U$. For TPSC, it is identical to the very left-hand side.

\begin{figure*}[t]
    \centering
    \includegraphics[width=\linewidth]{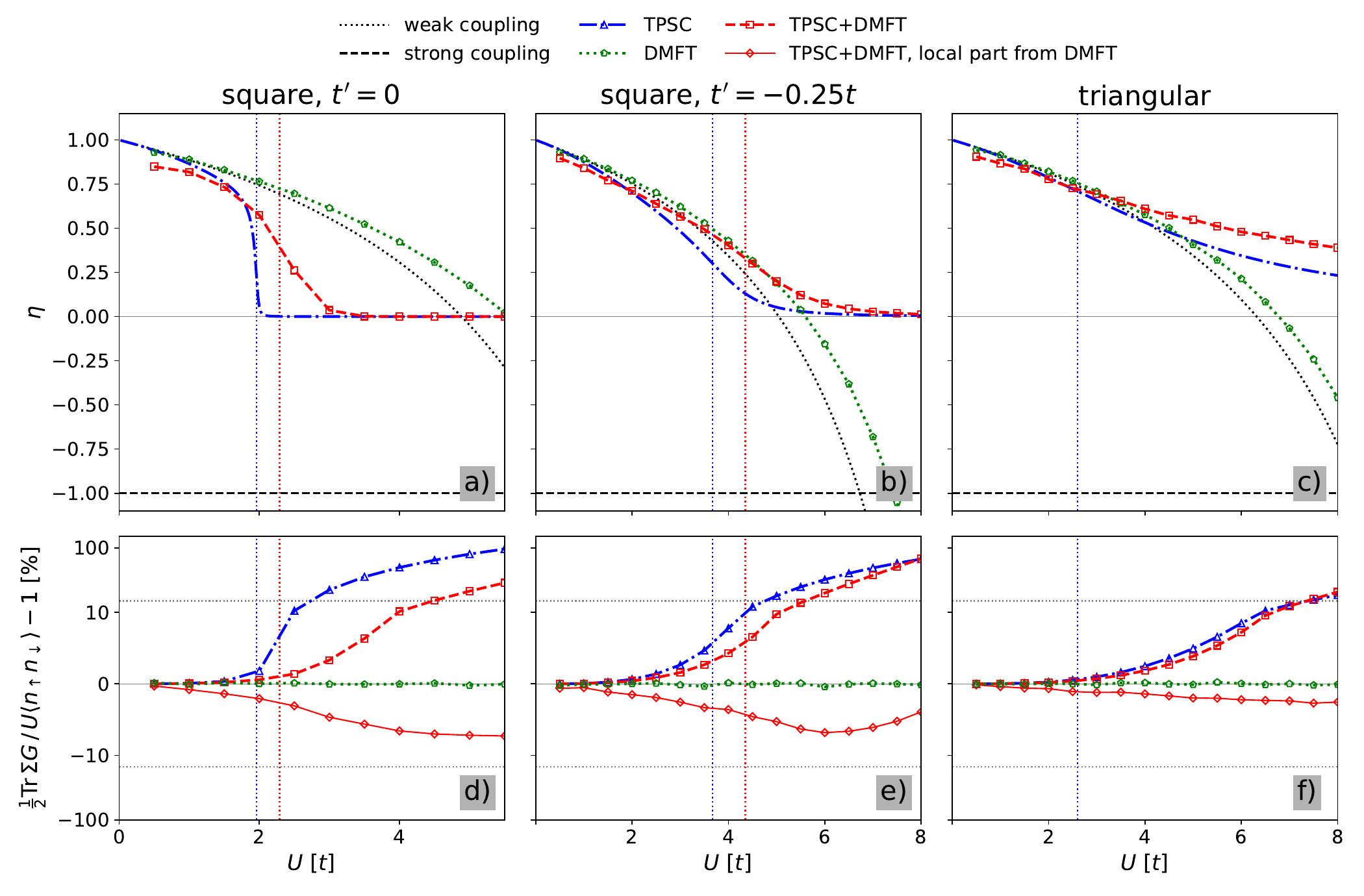}
    \caption{Upper panels: $\eta$ as a function of $U$; lower panels: relative violation of the sum
    rule~\eqref{eq:gm_sumrule}; square lattice at $\beta=10$, $n=1$, for $t'=0$ [panel a) \& d)], $t'=-0.25t$ [panel b) \& e)] and triangular lattice at $\beta=10$, $n=1$ [panel c) \& f)].
    $\eta$ is obtained from $U_\text{sp}$ for TPSC (blue, dash-dotted) and TPSC+DMFT (red, dashed), and from $\docc$
    for DMFT (green, dotted); the weak- and strong-coupling limits are shown as black dotted and dashed lines. The
    blue (red) vertical dotted line marks the inflection point $U^*$ of $\eta_\text{TPSC}$ ($\eta_\text{TPSC+DMFT}$).
    For TPSC+DMFT, the sum-rule violation is evaluated with the self-energy obtained from TPSC (red, dashed) and
    with its local part replaced by the DMFT self-energy (thin red line with diamonds). The gray dotted horizontal
    lines mark a violation of $\pm 15\%$.}
    \label{fig:validity_criterion}
\end{figure*}

Two limits of $\eta$ are known. At weak coupling, first-order perturbation theory gives
\begin{equation}
    \docc \approx \frac{n^2}{4} - aU, \qquad a>0\, ,
\end{equation}
and, thus,
\begin{equation}
    \eta \approx 1 - \frac{aU}{\frac{n^2}{4}-aU} \overset{U\rightarrow 0}{\longrightarrow} 1\, .
\end{equation}
At strong coupling, on the other hand, $\docc \approx C/U^2$, so that $\frac{U}{\docc}\frac{d\docc}{dU} \approx -2$ and
\begin{equation}
    \eta \overset{U\rightarrow \infty}{\longrightarrow} -1\, .
\end{equation}
For TPSC, $\eta$ can be written in a closed form. To this end, we define
\begin{equation}
    S_\nu(x) \equiv \frac{T}{N}\sum_{q}\left(\frac{\chi_0(q)}{1 - \frac{x}{2}\chi_0(q)}\right)^{\nu}\, ,
    \quad 0 \leq x < \frac{2}{\max_{q}\chi_0(q)}\, ,
\end{equation}
which obeys
\begin{equation}
\label{eq:S_derivative}
    \frac{d S_\nu(x)}{d x}
    = \frac{T}{N}\sum_{q}\frac{\frac{\nu}{2}\,\chi_0(q)^{\nu+1}}{\left(1 - \frac{x}{2}\chi_0(q)\right)^{\nu+1}}
    = \frac{\nu}{2} S_{\nu+1}(x)\, .
\end{equation}
With the ansatz, the TPSC spin sum rule, Eq.~\eqref{eq:tpsc_spin_sum_rule}, reads
\begin{equation}
    S_1(U_\text{sp}) = n - \frac{n^2}{2}\frac{U_\text{sp}}{U}\, .
\end{equation}
Differentiating with respect to $U$ and using Eq.~\eqref{eq:S_derivative} yields
\begin{equation}
\label{eq:eta_tpsc_closed_form}
    \eta = \frac{U}{U_\text{sp}}\frac{d U_\text{sp}}{d U}
    = \frac{n^2}{U S_2(U_\text{sp}) + n^2}\, .
\end{equation}
At small $U$, $\eta \approx 1 - U S_2(0)/n^2$, i.e. TPSC reproduces the exact weak-coupling coefficient
$a = S_2(0)/4$. Since $S_2 > 0$, however, $0 < \eta \leq 1$ for all $U$, and $\eta \to 0$ for $U\to\infty$ instead of
the strong-coupling value $-1$. As illustrated in Fig.~\ref{fig:validity_criterion}, $\eta_\text{TPSC}$ follows the
weak-coupling expression at small $U$, changes the sign of its curvature at some value of $U$ while still positive,
and then levels off towards zero without ever crossing it. 
 
Since $\eta = d\ln(U\docc)/d\ln U$ [Eq.~(\ref{eq:eta_def})], this is qualitatively wrong. The exact $\eta$ must change sign at the maximum of the potential energy $U\docc$, which lies at $U \approx 4.4t$ for $t'=0$ and $\beta=10$ according to determinantal quantum Monte Carlo data~\cite{Kapetanovic2020,Kapetanovic2019data}. The exact $\eta$ also bends at intermediate coupling, but it keeps
decreasing and passes through zero, whereas $\eta_\text{TPSC}$ levels off.

This observation suggests using the inflection point $U^*$ of $\eta$,
\begin{equation}
\label{eq:validity_condition}
    \frac{d^2\eta}{dU^2}(U^*) = 0\, ,
\end{equation}
as a characteristic interaction strength. Differentiating Eq.~\eqref{eq:eta_tpsc_closed_form} twice with respect to $U$,
using the chain rule and Eq.~\eqref{eq:S_derivative}, gives the closed formula
\begin{multline}
\label{eq:d2eta_dU2}
  \frac{d^2\eta}{dU^2}
  = \frac{\eta^3}{n^4}\biggl[
  \bigl(S_2 + \eta\, U_\mathrm{sp} S_3\bigr)\bigl(2 S_2 + 3\eta\, U_\mathrm{sp} S_3\bigr) \\
  - \frac{\eta\, U_\mathrm{sp} S_2}{1-\eta}\Bigl((1+\eta)\, S_3 + \tfrac{3}{2}\,\eta\, U_\mathrm{sp} S_4\Bigr)\biggr]\, ,
\end{multline}
where $S_\nu \equiv S_\nu(U_\text{sp}(U))$. It requires only sums of powers of the spin susceptibility, which are
available at no extra cost once TPSC has been solved.

For TPSC+DMFT, the two expressions in Eq.~\eqref{eq:eta_def} differ, since the ansatz no longer holds: computed from $\docc_\text{DMFT}(U)$, $\eta$ is by construction $\eta_\text{DMFT}$, which has no inflection point in the $U$ range considered (Fig.~\ref{fig:validity_criterion}). We therefore compute $\eta$ for TPSC+DMFT from $U_\text{sp}(U)$.

In the upper panels of Fig.~\ref{fig:validity_criterion}, we show $\eta(U)$ obtained from TPSC, from TPSC+DMFT (via $U_\text{sp}$), and from DMFT (via $\docc$) at $\beta = 10$ and $n = 1$, for the square lattice with $t'=0$ and $t'=-0.25t$ and for the triangular lattice. The lower panels show the relative violation of the sum rule in Eq.~\eqref{eq:gm_sumrule}. The vertical lines mark $U^*$: for TPSC, $U^* = 1.96t$ ($t'=0$), $3.67t$ ($t'=-0.25t$), and $2.60t$ (triangular lattice). For TPSC+DMFT,
Eq.~\eqref{eq:d2eta_dU2} does not apply; we locate the inflection point by finite differences of $U_\text{sp}(U)$ on the $U$ grid of the DMFT data ($\Delta U = 0.5t$). On the square lattice, this gives $U^* \approx 2.3t$ ($t'=0$) and $4.4t$ ($t'=-0.25t$), with an uncertainty of a few tenths of $t$.

On the square lattice, $U^*$ marks the onset of the steep increase of the violation of the Galitskii-Migdal sum rule, Eq.~\eqref{eq:gm_sumrule}, for both TPSC and TPSC+DMFT: at $U^*$, the violation is still below 6\%, and it exceeds 15\% between $0.7t$ and $2.2t$ above $U^*$. In the nested case, this happens early, at $U \approx 2t$, accompanied by a sharp drop of $\eta_\text{TPSC}$; for both values of $t'$, TPSC+DMFT shifts $U^*$ to larger $U$. On the triangular lattice, frustration prevents the renormalized classical regime at this temperature, and both $\eta$ and the violation of the sum rule change smoothly with $U$: at $U^* = 2.60t$, the violation in TPSC is only 0.6\%, and it reaches 15\% only at $U \approx 7.4t$, for TPSC and TPSC+DMFT alike, almost $5t$ above $U^*$. There, $U^*$ is a conservative estimate.

Thus, in all cases we studied, the $\eta$-criterion fails first, and the two checks divide the $U$ axis into three regimes. For $U<U^*$, TPSC+DMFT agrees well with CDMFT (square lattice, $t'=-0.25t$, $U=3t$), while TPSC overestimates $|\mathrm{Im}\,\Sigma|$ at the lowest Matsubara frequency by about 30\%. Beyond $U^*$, the results are not necessarily wrong: on the square lattice with $t'=0$ at $U=3t$, above $U^*=2.29t$ but with a sum-rule violation of only 3\%, the TPSC+DMFT self-energy agrees with CDMFT apart from the lowest Matsubara frequencies, whereas standalone TPSC, which violates the sum rule by 22\% at this point, deviates from CDMFT by a factor of three to five. Even where both criteria fail, the results can still be qualitatively right: on the triangular lattice at $U=8t$ (violation of about 20\%), TPSC+DMFT agrees qualitatively with CDMFT.

In summary, $U^*$ together with the sum-rule violation provides a validity criterion that needs no benchmark against other methods: results can be trusted for $U<U^*$, should be interpreted with care between $U^*$ and the point where the violation exceeds about 15\%, and must be validated externally beyond it. For TPSC the criterion is cheap: since $\eta_\text{TPSC}$ has a single inflection point in all cases we studied, $U>U^*$ is equivalent to $d^2\eta/dU^2>0$, which Eq.~\eqref{eq:d2eta_dU2} gives directly at a single $U$. For TPSC+DMFT, $U^*$ requires the DMFT double occupancy on a grid of $U$ values.

\section{Conclusion}\label{sec:conclusion}

We have efficiently implemented the single-band TPSC as well as the TPSC+DMFT method, and benchmarked it against numerically more involved methods on both the half-filled square and triangular lattices. On the square lattice, we showed that in the weak- to intermediate-coupling regime, the self-energies calculated from the TPSC+DMFT method in particular show excellent quantitative agreement with results obtained from the far more expensive CDMFT method. This holds both for the generic case, as well as for the case of perfect Fermi-surface nesting; additionally, in the latter case, where the model has an antiferromagnetic ground state, we have computed magnetic correlation lengths as a function of temperature. Again, we find excellent numerical agreement between the TPSC+DMFT result and the numerically exact Diagrammatic Monte-Carlo solution.

On the triangular lattice, we have pushed the method even further, going as far as $U=8$. Here, we compare the on-site and nearest neighbor component of the self-energy with a CDMFT solution obtained on a 3-site triangular cluster with the FTPS-solver. For the on-site component, we find good numerical agreement between the TPSC+DMFT solution and the CDMFT solution while the agreement between TPSC and CDMFT is only qualitative.
Of course, single-site DMFT, whose non-local parts vanish by construction, cannot capture the nearest-neighbour component. The TPSC+DMFT solution, which adds momentum dependence manages to reproduce the qualitative behavior of the CDMFT solution even at the relatively large interaction strength of $U=8$.
Additionally, we find good qualitative and also passable numerical agreement between the static spin susceptibility calculated from stand-alone TPSC and BSE-DMFT from Ref.~\cite{triangular_benchmark_paper}.

Finally, we have analysed the validity of the TPSC method, and have proposed a quantitative criterion to gauge the reliability of the TPSC result, which can be computed from the TPSC solution itself and does not depend on external benchmark data for validation. For TPSC, it can furthermore be computed at no extra cost once the TPSC solution is obtained.

In summary, our findings show that the TPSC+DMFT provides non-local correlations at the same computational cost as a DMFT calculation, compared to CDMFT that scales exponentially with the non-local correlation range captured~\cite{cellular_dmft, Maier2005, Troyer-Wiese_2005}, and DiagMC that is plagued by slow convergence of the perturbative expansion in non-trivial parameter regimes~\cite{VANHOUCKE201095,Rossi_2017, Simkovic_2019, Simkovic_2020}.

\section*{Acknowledgments}
We thank Kilian Fraboulet for critical reading of our manuscript. H.U.R.S. acknowledges financial support from the Swedish Research Council (Vetenskapsrådet, VR) grant number 2024-04652 and funding from the European Research Council (ERC) under the European Union’s Horizon 2020 research and innovation programme (grant agreement No. 854843-FASTCORR). T.~S. acknowledges funding from the Deutsche Forschungsgemeinschaft (DFG) through research unit FOR5249 ``QUAST'' project No.~449872909 (Project P4). 
M.~A. and X.~L. acknowledge financial support from the Austrian Science Fund (FWF), through projects No. 10.55776/ESP510 (EPHESOX) and 10.55776/FG3400 (AIVAMOS).
The authors gratefully acknowledge the scientific support and HPC resources provided by the computing service facility of the MPI-FKF, responsible for the Bordeaux cluster.

\section*{data availability}

The numerical data, together with the scripts that produced it, is available from a permanent repository~\cite{landerl_2026_2dgt9-qq138}. Our implementation of the TPSC-solver is available as part of the TRIQS application \verb|triqs_tprf|, the Two-Particle Response Function toolbox (TPRF)~\cite{TPRF321}, see Appendix~\ref{app:comp}.

The code for the FTPS-solver can be made available upon reasonable request.

\appendix
\section{Computational Details}
\label{app:comp}

All results presented in this paper were calculated using the Toolbox for Research on Interacting Quantum Systems (TRIQS)~\cite{TRIQS2015}. The TPSC solver was developed by us and is publicly available as part of the TRIQS application \verb|triqs_tprf|, the Two-Particle Response Function toolbox (TPRF)~\cite{TPRF321}, see Appendix~\ref{sec:appendix_TPSC}. The single-site DMFT calculations were performed using the TRIQS application \verb|triqs_ctseg|~\cite{CTSEG}, an implementation of the continuous-time quantum Monte Carlo hybridization-expansion algorithm in the segment picture~\cite{Werner:2006rt, *Werner:2006qy, *Haule:2007ys, Gull2011}. The large square lattice CDMFT clusters were solved using the TRIQS application \verb|triqs_ctint|, an implementation of the continuous-time quantum Monte Carlo interaction expansion~\cite{Rubtsov2005, Maier2005}, see Appendix~\ref{app:cdmft}. The CDMFT calculations on the triangular lattice were instead done using the fork tensor product states (FTPS) method~\cite{Bauernfeind, Bauernfeind_TDVP, Bauernfeind_SrMnO3, FTPS_disorder, Schnait}, see Appendix~\ref{sec:appendix_FTPS}.

\subsection{Two-particle self consistent (TPSC) approach}
\label{sec:appendix_TPSC}

Our TPSC implementation is based on the TRIQS library and is distributed as the Python module \verb|triqs_tprf.tpsc_solver| in the TPRF toolbox.

Since TPSC is structurally similar to the Random Phase Approximation (RPA), supplemented by an outer scalar self-consistency~\cite{spin_charge_fluctuations_vilk_tremblay}, it has the same asymptotic computational complexity. Its cost scales linearly in the number of imaginary-time/Matsubara-frequency points $N$, while requiring transformations between the time and frequency representations.

The standard equidistant discretization -- with Matsubara high-frequency tail corrections -- scales as $N \sim \mathcal{O}(\beta)$ with respect to the inverse temperature $\beta$. This is in stark contrast to the compact Discrete Lehmann Representation (DLR)~\cite{DLR2022} that uses non-equidistant grids and achieves optimal $N \sim \mathcal{O}(\log \beta)$ scaling. In TRIQS, both representations are implemented as different discretization meshes, with the DLR mesh types using the C++ library \verb|cppdlr|~\cite{Kaye2024cppdlr}. Reference implementations are also available in Julia, Python, and Fortran~\cite{Kaye2022libdlr}.

Our TPSC implementation is -- thanks to the modularity of TRIQS -- discretization-mesh agnostic and can be used with both DLR and equidistant meshes. In practice, for the calculations presented here we find that using the compact DLR grids reduces $N$ by one or two orders of magnitude (typically from $N=1000$ to $N=10$), speeding up the calculations by a comparable factor. This drastic reduction in the memory footprint also enables calculations at unprecedented momentum space resolutions, see e.g.~Fig.~\ref{fig:susceptibilities_U2}.

\subsection{Cluster dynamical mean-field theory (CDMFT)}
\label{app:cdmft}
In order to progressively include spatial correlations on top of the purely local ones already accounted for by single-site DMFT, CDMFT~\cite{cellular_dmft,afm_sc_cuprates_cdmft,Maier2005} tiles the Hubbard model lattice by means of (interacting) real space clusters of size $N_c$. This tiling results in a superlattice Green function~\cite{center_focused_extrapolation_dmft}
\begin{equation}
\label{Eq:G}
    G^{\mathrm{ij}}_{\mathbf{k}\sigma}(\i\omega_n)=\left[\left[(\i\omega_n+\mu) \mathds{1}-\varepsilon_{\mathbf{k}}-\Sigma_{\mathbf{k}\sigma}(\i\omega_n)\right]^{-1}\right]^{\mathrm{ij}},
\end{equation}
with $\mathrm{ij}$ being cluster site indices, and a matrix $\varepsilon_{\mathbf{k}}$ [with $\mathbf{k}$ being vectors of the corresponding reduced Brillouin zone (RBZ)] describing the hopping processes within and between unit cells. Similarly to single-site ($N_c=1$) DMFT, the cluster is self-consistently embedded into a bath with the self-consistency condition
\begin{equation}
    G^{\mathrm{ij}}_{\mathrm{loc},\sigma}(\i\omega_n)=\int_{\mathbf{k}\in\mathrm{RBZ}}G^{\mathrm{ij}}_{\mathbf{k} \sigma}(\i\omega_n)\overset{!}{=}G^{\mathrm{ij}}_{\text{imp},\sigma}(\i\omega_n),
    \label{eq:approx_1P_Gf}
\end{equation}
where $G^{\mathrm{ij}}_{\text{imp},\sigma}(\i\omega_n)$ represents the (cluster) impurity Green function. Similarly to DMFT, the 
self-energy is approximated as
\begin{equation}
    \Sigma^{\mathrm{ij}}_{\mathbf{k}\sigma}(\i\omega_n)\approx\Sigma^{\mathrm{ij}}_{\text{imp},\sigma}(\i\omega_n).
    \label{eq:approx_1P}
\end{equation}
Hence, spatial correlations within the cluster are exactly retained, whereas longer-ranged correlations are accounted for only on the mean-field level. The cluster impurity problem for the square lattice is solved by the continuous-time quantum Monte Carlo~\cite{Gull2011} solver in its interaction expansion (CT-INT)~\cite{Rubtsov2005}, an application of the TRIQS library~\cite{TRIQS2015}. For the triangular lattice calculations FTPS is used, see Appendix~\ref{sec:appendix_FTPS}.

As CDMFT breaks translational invariance, in order to obtain quantities in momentum space, we use the center-focused~\cite{center_focused_extrapolation_dmft} self-energy periodization scheme. For more detailed discussions of periodization schemes see, e.g.,~\cite{Meixner2024,Sakai2012,Meixner2021}.

\subsection{Fork tensor product states (FTPS)}
\label{sec:appendix_FTPS}
The method of Fork Tensor Product States (FTPS)~\cite{Bauernfeind, Bauernfeind_TDVP, Bauernfeind_SrMnO3, FTPS_disorder, Schnait} was originally developed for solving multi-orbital Anderson impurity problems as often encountered in DMFT calculations. It has since been successfully extended to realistic correlated materials, most notably serving as a benchmark for the well-known correlated metal SrVO$_3$~\cite{Bauernfeind}, where it enables high-resolution real-frequency spectra and captures complex multiplet structures that are challenging to resolve with other multi-orbital approaches.  While early implementations relied on time-evolution schemes such as the Time-Evolving Block Decimation (TEBD), a key advancement was the formulation of a Time-Dependent Variational Principle (TDVP) for loop-free tensor networks and its application to the FTPS geometry~\cite{Bauernfeind_TDVP}. This development is particularly important as it allows for the efficient treatment of general Hamiltonians, including off-diagonal hybridization terms in the bath, which are inaccessible or highly inefficient within standard TEBD approaches. The inclusion of such off-diagonal hybridizations is essential for describing physically relevant situations, for instance in the presence of spin–orbit coupling or crystal-field distortions, thereby significantly extending the applicability of FTPS to realistic multi-orbital systems. Beyond benchmark systems, FTPS has also been applied within realistic multi-band DMFT calculations, for instance in SrMnO$_3$, where it allows one to resolve subtle high-energy spectral features in multi-orbital $d$–$dp$ models and achieve quantitative agreement with photoemission and x-ray absorption experiments~\cite{Bauernfeind_SrMnO3}. Moreover, FTPS has been combined with extensions of dynamical mean-field theory that incorporate disorder, such as the Blackman–Esterling–Berk formalism for off-diagonal disorder~\cite{FTPS_disorder}. In this context, the method enables the computation of real-frequency spectral functions in systems with both interactions and disorder, revealing interaction-driven transitions from alloy band insulators to correlated metals and ultimately to Mott insulating phases. Also in the spin–orbit coupled iridate Ba$_2$YIrO$_6$, the FTPS solver has been used to reach the groundstate and investigate its magnetic properties, revealing the absence of magnetic ordering despite the presence of small instantaneous moments and highlighting the role of strong quantum fluctuations and dynamical screening in suppressing long-range order~\cite{Schnait}.

Up till now FTPS has been applied to various systems proving its capabilities as a multi-orbital impurity solver used in the framework of DMFT. We on the other hand decided to test its applicability as a multi-site impurity solver for cluster extensions of DMFT like CDMFT. FTPS yields results directly on the real frequency axis, hence no need for difficult analytical continuation schemes. Another major advantage is that one can avoid the infamous fermionic sign problem which often occurs in Continuous Time Quantum Monte Carlo (CT-QMC) calculations. Especially for the Hubbard model on the triangular lattice this can be a problem since the lattice is non-bipartite which leads to geometric frustration.

For the triangular lattice we chose a three site CDMFT approach using FTPS. Contrary to multi-orbital DMFT the local Hamiltonian now explicitly contains the hoppings between each cluster site. 

\begin{equation} \label{eq:Delta_tri_ftps_cl}
\Delta(\omega)=\omega+\mathrm{i}\eta-G_0^{-1}(\omega)-h_\text{loc},
\end{equation}
where the matrix \(h_\text{loc}\) is given by
\begin{equation} \label{eq:hloc_matrix_tri}
h_\text{loc} = \begin{bmatrix}
\mu & -t  & -t\\
-t & \mu & -t\\
-t & -t & \mu\\
\end{bmatrix}
\end{equation}
\\

\begin{figure}[h]
    \centering
    \includegraphics[width=\linewidth]{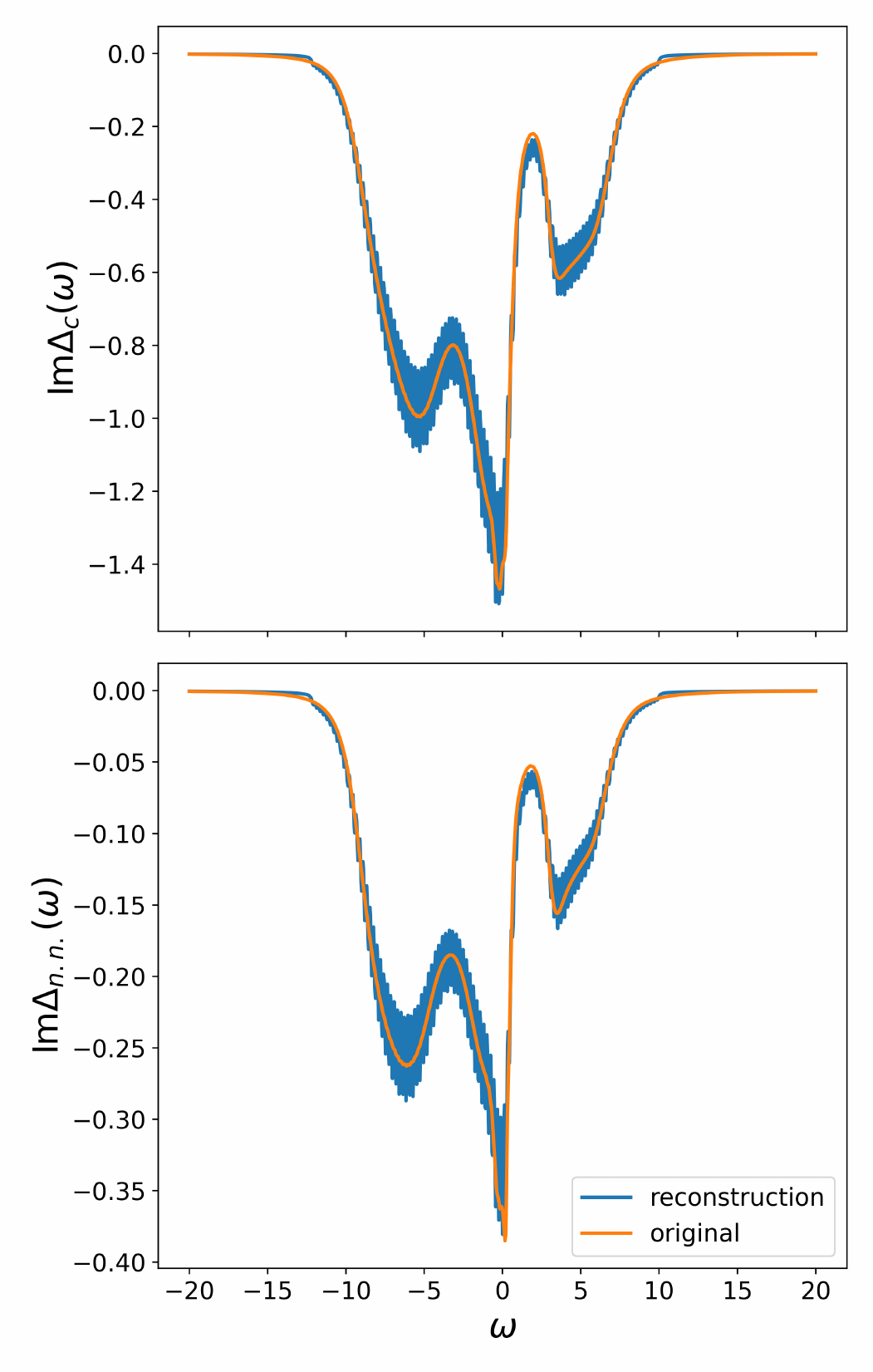}
    \caption{FTPS hybridization function for 3-site CDMFT at $U=8$, the original one (calculated from local Green's function) in orange and the reconstructed (solver input) in blue, comparison between on-site and nearest neighbor contribution.}
    \label{fig:ftps_hyb}
\end{figure}

The imaginary part of the on-site and nearest-neighbor hybridization functions (Fig.~\ref{fig:ftps_hyb}) at $U=8$ as well as their reconstructions due to the discrete number of bath sites used in FTPS are shown below.

The orange line represents the original hybridization function and the blue line is the reconstructed one used for the impurity solver. Above the on-site contribution is shown, whereas below we show the nearest neighbor part. The functional form is very similar for both, however the magnitude is smaller but still comparable in the nearest neighbor case, indicating a strong off-diagonal contribution due to the hopping between cluster sites. 

During the FTPS workflow these hybridization functions will be reconstructed by $101$ discrete bath sites (Fig.~\ref{fig:ftps_hyb}). Furthermore we used a spectral broadening of $\eta=0.1$. We used 150 timesteps with a stepsize of $0.1$ during the time evolutions. For the whole calculations we restricted the bond dimension to $100$ and the truncated weight to $10^{-9}$ in order to make the calculations feasible. The calculations lasted for about $15$ hours on $12$ cores per iteration, where the computationally most expensive parts are the ground state calculations using DMRG.

In order to remove numerical artifacts in the high-frequency regime, we fitted the imaginary part of the self-energy (Fig.~\ref{fig:ftps_self_energies}) at large Matsubara frequencies to a linear form 
\(\text{Im }\Sigma(\iwn)\approx a\omega_n+b\), where the coefficients $a$ and $b$ were determined via a least-squares fit. Subsequently we removed the fitted contribution to enforce the asymptotic condition \(\text{Im }\Sigma(\iwn)\rightarrow 0\).

Although leading to meaningful results, using FTPS for CDMFT has to be done carefully, especially at frequencies close to zero due to the long time evolutions. Also some numerical instabilities can lead to violations of the high frequency behavior of the self-energy for example. Furthermore for larger clusters the strongly increasing entanglement drastically reduces performance or even prohibits calculations at all.

% Bibliography %
\newpage
\bibliography{ref.bib}

\end{document}